\documentclass[letterpaper,aps,prd,reprint,nofootinbib]{revtex4-2}
\usepackage{amsmath,amssymb,graphicx,url}
\usepackage[hidelinks]{hyperref}
\AtBeginDocument{\pdfpagewidth=8.5in\pdfpageheight=11in}
\begin{document}
\title{Chromatic systematics and partial identification of energy evolution in relativistic blast waves}
\author{Sachin Pandey}\email{astrosachinphy@gmail.com}
\author{K. K. Sharma}\email{kks@nith.ac.in}
\affiliation{Department of Physics and Photonics Science, National Institute of Technology Hamirpur, Himachal Pradesh, India}
\begin{abstract}
A measured afterglow diameter can grow faster than the geometric edge of a relativistic blast wave. In a selected constant-energy Blandford--McKee wind model with smooth optically thin synchrotron emission, the logarithmic width-to-edge conversion slope is 0.03487 over a decade in time. If this contribution is omitted, a one-sided test at the nominal 95\% confidence level has a false-positive probability of 96.7\% for a Gaussian slope error of 0.01. We ask which energy histories remain compatible with an expansion measurement under specified physical and measurement uncertainties. For a spherical ultrarelativistic similarity phase in a medium with density index $0\le k\le2$, the energy exponent $e$ lies in the sharp interval $4h-3\le e\le8h-5$, where $h$ is the geometric expansion slope. We generalize the bounds to linked density phases, retain swept mass and evolving dynamical normalizations, and account for estimator bias, finite-baseline visibility measurements, and uncertainty in the time origin. At matched dimensionless baseline coverage, a simultaneous-frequency size contrast removes the injection-break contribution in a one-break similarity model. Separate cooling and absorption calculations delimit this correction. Of 20,000 synthetic visibility realizations, all precise-growth trials and 3.94\% of noisy-growth trials yield a positive lower energy bound, whereas none of the null trials do when the supplied systematic allowances are used. The selected VLBI measurements lack the independent constraints required by the test. We do not infer energy growth in an observed burst or establish a universal morphology calibration.
\end{abstract}
\maketitle
\section{Introduction}
Relativistic blast waves encode the transfer of energy from an outflow to its surroundings. In gamma-ray burst (GRB) afterglows, the temporal evolution of an unresolved synchrotron flux is sensitive to energy, density and microphysics; the apparent image edge instead probes the dynamics through equal-arrival-time geometry [1--7]. The question addressed here is an inverse problem: which values of the effective forward-shock energy exponent can be ruled out by a measured expansion law when the external density and image conversion are incompletely specified?

The relation used below follows from Blandford--McKee dynamics and equal-arrival-time image geometry [4,5,8,9]. Rather than deriving a new similarity solution, we use the relation to constrain an inverse problem. Following the partial-identification approach [10], we retain all energy exponents consistent with the admissible density, dynamics and measurement parameters. We conclude that the energy grows only if the smallest admissible exponent is positive. A sharp bound means that its endpoint is attainable within the specified algebraic set; it does not imply that every extremum corresponds to a realizable hydrodynamic trajectory.

Sections II and V--VI treat the density dependence of energy bounds for individual and linked phases. Section III retains the swept mass explicitly and identifies the terms introduced by evolving dynamical normalizations. Section IV separates image-edge motion from measured brightness widths and bounds the effect of morphology on fixed slope estimators and finite-baseline moment estimates. Section VII treats uncertainty in the explosion-time reference. Section VIII then tests the combined inference on synthetic visibilities with known inputs. The contribution lies in combining these constraints into an energy-sign test, not in the individual similarity laws, linear-programming methods, summation-by-parts identity or envelope theorem. Numerical agreement does not establish the physical size of a nuisance allowance.

Throughout, $t$ denotes source-frame photon arrival time. We distinguish the shock Lorentz factor from that of the downstream fluid and retain a consistent definition of effective forward-shock energy. The bounds do not distinguish central-engine mechanisms. In Sec. X we calculate a chromatic counterexample and examine a simultaneous-frequency diagnostic; Sec. XI considers published VLBI size measurements. The Supplemental Material [39] reports the exploratory fluid calculations and their unresolved convergence limitations.
\section{Spherical relativistic similarity and the sign of energy evolution}
For a decelerating spherical ultrarelativistic similarity phase with constant dimensionless dynamical normalizations, let $h$ be the logarithmic slope of the apparent transverse shock edge with respect to source-frame photon arrival time and $e$ the logarithmic slope of effective forward-shock energy. For a density power law with $0\le k\le2$,
\begin{equation}
4h-3\le e\le8h-5.
\end{equation}
For example, $h=0.80$ permits $0.20\le e\le1.40$, corresponding to an energy growth factor of at least $10^{0.20}=1.58$ over a decade. At $h=0.72$ the interval is $[-0.12,0.76]$. These are hypothetical geometric slopes, not measured GRB slopes.
\subsection{Equal-arrival-time geometry}
We measure laboratory time $T$ and source-frame photon arrival time $t$ from the explosion. Consider a decelerating spherical shock, or a locally spherical portion of a jet before its edge matters. For emission at polar angle $\theta$, $t=T-R(T)\cos\theta/c$. At a fixed arrival time the squared projected radius is
\begin{equation}
P(T;t)=R(T)^2-c^2(T-t)^2.
\end{equation}
At a smooth interior maximum, stationarity gives $c(T-t)=R\beta_{\rm sh}$, where $\beta_{\rm sh}=\dot R/c$. Thus $R_\perp=R/\Gamma_{\rm sh}$, with $\Gamma_{\rm sh}=(1-\beta_{\rm sh}^2)^{-1/2}$. Here $R$ is evaluated at the maximizing emission epoch rather than on the line of sight at the same arrival time [4,5,9].

For $\Gamma_{\rm sh}^2\propto R^{-m}$ with $m>0$, both radial and angular delays scale as $R^{m+1}$ in the ultrarelativistic limit. Define $r=d\ln R/d\ln t$ and $h=d\ln R_\perp/d\ln t$. Then
\begin{equation}
r=\frac1{m+1},\qquad h=\frac{1+r}{2},\qquad 0<r<1.
\end{equation}
An asymptotic similarity phase requires fixed dimensionless normalizations. A sustained relativistic wind may drive a self-similar forward shock, contact discontinuity and reverse shock when both shocks are relativistic and the wind Lorentz factor greatly exceeds that of the forward shock [3]. The dimensionless energy integral depends on the profile and the energy convention. For fixed profiles and integration limits the shocked-ambient energy scales as $\Gamma_{\rm sh}^2Mc^2$; the arrival-time normalization is constant at leading order for fixed $m$. Neither argument bounds normalization drift at injection onset or cessation, through reverse-shock evolution outside similarity, or at finite-Lorentz-factor transitions.

An uncertain time origin also changes the slope: if $R_\perp\propto t^h$ and $\tau=t-\Delta$, the local fitted slope is $h\tau/(\tau+\Delta)$, and the fitted secant is $h\ln[(\tau_b+\Delta)/(\tau_a+\Delta)]/\ln(\tau_b/\tau_a)$. Redshift rescaling does not remove this effect (Sec.~VII).
\subsection{Sharp single-phase bounds}
Let $\rho\propto R^{-k}$ and $E\propto t^e$. Similarity gives $E\propto\Gamma_{\rm sh}^2R^{3-k}$ and $t\propto R/\Gamma_{\rm sh}^2$ [3,8,11]. Eliminating $\Gamma_{\rm sh}$ yields $E\propto R^{4-k}/t$, so
\begin{equation}
e=(4-k)r-1=(4-k)(2h-1)-1.
\end{equation}
Expansion and deceleration require $-1<e<3-k$. The inferred energy is the effective blast-wave energy, not the central-engine supply. For $k\in[k_{\min},k_{\max}]\subset[0,3)$ the extrema are
\begin{align}
e_-&=(4-k_{\max})(2h-1)-1,\\
e_+&=(4-k_{\min})(2h-1)-1.
\end{align}
Since $r>0$, $e$ decreases continuously with $k$; both endpoints are attained in the algebraic set. For $0\le k\le2$, all densities imply growth only for $h>3/4$, and loss only for $h<5/8$. At either threshold constant energy remains possible. Intersect with $[0,\infty)$ if an independent restriction requires $e\ge0$; an empty intersection means incompatible assumptions. The interval width $(k_{\max}-k_{\min})(2h-1)$ persists for exact $h$. If a positive lower bound $B$ holds over a similarity phase, $E(t_b)/E(t_a)\ge(t_b/t_a)^B$.
\begin{figure*}[t]
\centering\includegraphics[width=.90\textwidth]{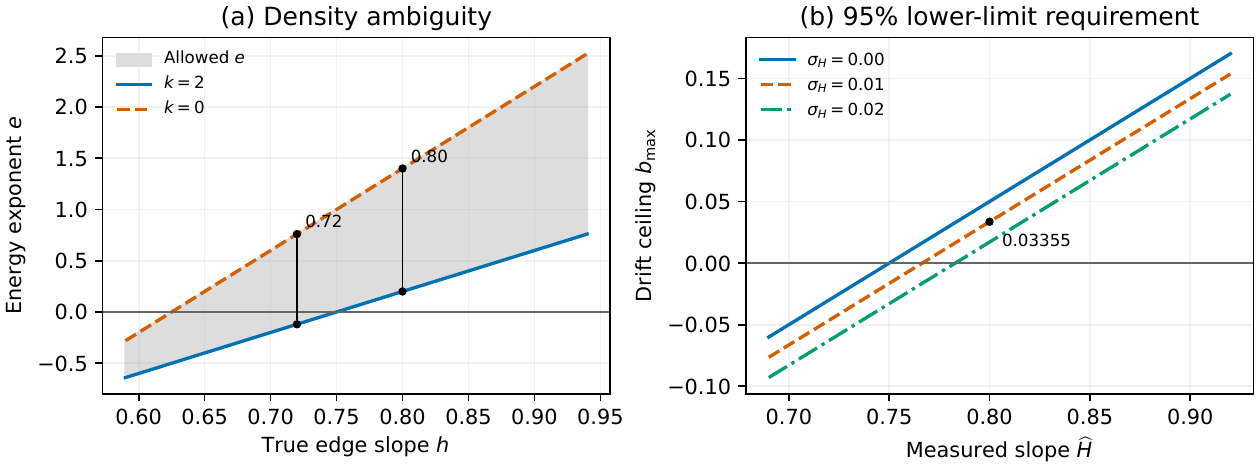}
\caption{Single-phase bounds for spherical ultrarelativistic similarity. Left: admissible energy exponent for $0\le k\le2$, with hypothetical slopes 0.72 and 0.80. Right: the drift ceiling $b_{\max}=\widehat H-3/4-1.645\sigma_H$ for a prespecified one-sided 95\% Gaussian limit with known origin and $\kappa=1$. A positive ceiling permits a nonnegative allowance strictly below it; a negative ceiling rules out certification. For fixed correlated fits divide a positive ceiling by $\kappa$ (Sec.~IV A). Equation (41) treats origin uncertainty for secants. These are design examples.}
\end{figure*}
\section{Departures from similarity: exact spherical identities}
\subsection{Swept mass and normalization evolution}
Differentiating the maximum of Eq.~(2) by the envelope theorem [12] gives $h=tc\beta_{\rm sh}\Gamma_{\rm sh}^2/R$ for a smooth, locally unique interior maximum. Define $M(R)=4\pi\int_0^R\rho(R')R'^2dR'$, $s=d\ln M/d\ln R$, and positive dimensionless factors
\begin{equation}
E=Q_E\Gamma_{\rm sh}^2Mc^2,\qquad t=\frac{Q_tR}{c\Gamma_{\rm sh}^2}.
\end{equation}
These definitions do not close the fluid equations. Eliminating $\Gamma_{\rm sh}$ gives $E=Q_EQ_tMRc/t$ and $R_\perp^2=Rct/Q_t$. With $\delta_E=d\ln Q_E/d\ln t$ and $\delta_t=d\ln Q_t/d\ln t$, $r=2h-1+\delta_t$ and
\begin{equation}
\boxed{e=(1+s)(2h-1)-1+\delta_E+(2+s)\delta_t.}
\end{equation}
The relation also holds for finite-interval logarithmic secants with $s=\ln(M_b/M_a)/\ln(R_b/R_a)$ and $R_b>R_a$ when the edge relation holds at both endpoints. The local density index does not determine accumulated mass after a transition. For a global power law with no additional inner mass, $s=3-k$; Eq.~(4) follows when normalization slopes vanish. With independent $s\in[s_-,s_+]$, $h\in[h_-,h_+]$, $|\delta_E|\le\eta_E$ and $|\delta_t|\le\eta_t$, the exact extrema over the rectangular set are
\begin{align}
e_-&=\min_{s\in\{s_-,s_+\}}\big[(1+s)(2h_--1)\nonumber\\&\hspace{2.6em}-1-\eta_E-(2+s)\eta_t\big],\\
e_+&=\max_{s\in\{s_-,s_+\}}\big[(1+s)(2h_+-1)\nonumber\\&\hspace{2.6em}-1+\eta_E+(2+s)\eta_t\big].
\end{align}
For $s\ge0$, monotonicity in $h,\delta_E,\delta_t$ fixes their endpoint choices. The objective is affine in $s$, giving attainment at an endpoint. Correlations or physical constraints may narrow the interval; Appendix A treats a density-coupled deceleration margin.
\subsection{A swept-mass bound for non-power-law environments}
Instead of using the density index at the shock [11,13], suppose $\rho>0$ is locally absolutely continuous in $\ln R$, and throughout $0<R\le R_b$,
\begin{equation}
k_-\le-\frac{d\ln\rho}{d\ln R}\le k_+<3
\end{equation}
almost everywhere, with no additional inner mass. Then
\begin{equation}
3-k_+\le s(R)\le3-k_-.
\end{equation}
The same interval encloses the mass secant for $0<R_a<R_b$. Global power laws attain both endpoints. Substituting $s_-=3-k_+$ into Eq.~(9) gives the sufficient condition
\begin{equation}
h_->\frac12+\frac{1+\eta_E+(2+s_-)\eta_t}{2(1+s_-)}.
\end{equation}
The right-hand side decreases with $s$ because it equals $1/2+\eta_t/2+(1+\eta_E+\eta_t)/[2(1+s)]$. This is equivalent to positivity of the rectangular lower bound, not a necessary condition in a specific physical model. With $k_+=2$ and zero drifts the threshold is $3/4$; assumed allowances $\eta_E=0.02$, $\eta_t=0.01$ raise it to 0.7625. The gradient condition applies throughout the swept region.
\subsection{Proof and finite-inner-radius extension}
Integrating Eq.~(11) from $xR$ to $R$ for $0<x\le1$ gives
\begin{equation}
x^{-k_-}\le\frac{\rho(xR)}{\rho(R)}\le x^{-k_+}.
\end{equation}
Because $k_+<3$, the upper envelope is integrable with weight $x^2$. Integrating yields
\begin{equation}
\frac1{3-k_-}\le\frac{M(R)}{4\pi\rho(R)R^3}\le\frac1{3-k_+}.
\end{equation}
Taking reciprocals proves Eq.~(12), since $s=4\pi\rho(R)R^3/M$. The secant is the average of $s$ in $\ln R$. For finite $R_0>0$, let $x_0=R_0/R$ and $M_0=M(R_0)\ge0$ be known. Define
\begin{equation}
J(k,x_0)=\frac{1-x_0^{3-k}}{3-k},\quad \mu_0=\frac{M_0}{4\pi\rho(R)R^3}.
\end{equation}
If Eq.~(11) holds for $R_0\le R'\le R$, integration gives
\begin{equation}
\frac1{\mu_0+J(k_+,x_0)}\le s(R)\le\frac1{\mu_0+J(k_-,x_0)}.
\end{equation}
Outer power-law profiles attain the endpoints at fixed $M_0$ and $\rho(R)$, absent further interior matching or dynamical constraints. Without an upper bound on $M_0$, $s$ can approach zero. An independently restricted $M_0$ can be propagated through monotonicity in $\mu_0$. A secant requires local bounds over its entire interval, not only at the outer endpoint.
\subsection{Kinematic extension and geometric limitations}
For an on-axis jet define $G(t)=R_{\perp,\mathrm{jet}}/R_{\perp,\mathrm{sph}}$ relative to a specified spherical reference. Its slope is $h_{\rm jet}=h_{\rm sph}+g_G$. If an independent model establishes $|g_G|\le b_G$ and Eq.~(8) applies to the reference, enlarge the inferred spherical slope interval by $b_G$. This is a kinematic correction, not a jet evolution law. Angular structure, viewing angle, lateral flow and the energy convention require a physical jet model [9,14--18].
\subsection{Prescribed-trajectory tests}
For a continuous density with indices $k_1,k_2$, normalized at transition radius unity, use the prescribed swept mass
\begin{equation}
M(R)=\begin{cases}R^{3-k_1},&R\le1,\\1+\dfrac{3-k_1}{3-k_2}(R^{3-k_2}-1),&R>1.\end{cases}
\end{equation}
In units $c=1$ the trajectories take $E(R)=G_0^2R^a$, $\Gamma_{\rm sh}^2=E/M$ and $Q_E=1$. Integrate $T-R=\int_0^R(\beta_{\rm sh}^{-1}-1)dR'$ so that at the edge $t=T-R+R(1-\beta_{\rm sh})$. For global power-law density, $a=e(4-k)/(1+e)$ at leading order. The historical tests evaluated 100 pure-power-law histories and 54 transition intervals. Replacing the outer density index by the mass secant reduces the maximum exponent discrepancy from 1.396 to 0.394 in the transitions; retaining $\delta_t$ recovers the imposed exponent to $1.53\times10^{-15}$. This tests an identity, not the prescribed energy law. In a separate 54-case four-velocity grid the maximum slope departures were 0.0141, 0.00200 and 0.000494 for minimum shock Lorentz factors 2, 5 and 10. These are not calibrated physical bounds. The original numerical verification records are not in the current archive.
\section{The apparent edge and the measured brightness width}
A Gaussian full width at half maximum $D$ from interferometric data need not equal the geometric diameter. Write $D=C(t)R_\perp/d_A$, where $d_A$ is angular-diameter distance. Then $H=h+g_C$, $g_C=d\ln C/d\ln t$. A constant conversion cancels from the slope; a time-dependent one does not [6,7]. If $|g_C|\le b$ almost everywhere, the secant bias is bounded by $b$, so $H-b>3/4$ suffices for growth in the spherical $0\le k\le2$ model. The allowance must be justified independently.

For a prespecified Gaussian slope estimate $\widehat H$ with standard error $\sigma_H$, the one-sided 95\% lower endpoint is $h_-=\widehat H-1.645\sigma_H-b$ for a secant, or with $b$ replaced by $\kappa b$ for a fixed correlated fit (Sec.~IV A). Subject to a compatible physical slope set, the condition for a positive lower bound is
\begin{equation}
b<\widehat H-\frac34-1.645\sigma_H\qquad(\kappa=1).
\end{equation}
With uncertain origin, replace $L=\widehat H-1.645\sigma_H$ by $L/Q_+$ from Eq.~(41). At $\widehat H=0.80,\sigma_H=0.01$, the ceiling is 0.03355; $b=0.01$ gives a lower energy exponent 0.0942. At $\widehat H=0.72$ the single-phase test cannot certify growth even with exact measurement. These limits do not incorporate dynamical normalization or nonspherical errors.

For a circular intensity profile $I(u)\propto u^a$, $u=\theta/\theta_{\rm edge}\in[0,1]$, $a>-2$, $\langle u^2\rangle=(a+2)/(a+4)$. The Gaussian moment diameter obeys $D^2=4\ln2\langle\theta^2\rangle$ for the radial two-dimensional second moment (as in Sec.~X). A uniform disk changing to a thin ring at fixed edge increases $C$ by $\sqrt2$, giving a decade slope $\log_{10}\sqrt2=0.151$. This limiting example is not a physical prediction. A changing dimensionless baseline can also cause drift with a fixed normalized profile. Define $q=2\pi B_p\theta_{\rm edge}/\Lambda$ with known total flux. Disk and ring visibilities are $2J_1(q)/q$ and $J_0(q)$. Matching a positive first-lobe amplitude $v$ to a Gaussian gives $C(q)=4\sqrt{-\ln2\ln v}/q$. For a decade with $h=0.72$, the disk and ring examples give apparent drifts 0.0050 and 0.0159 at initial $q=0.2$, and 0.0118 and 0.0417 at $q=0.3$. Fixed dimensionless coverage removes this effect for a static profile. An allowance $b=0.01$ permits only about 2.3\% change in conversion over a decade [19,20].
\subsection{Sharp systematic bounds for fixed slope estimators}
For fixed GLS with design $X=(1,x)$ and positive-definite covariance $K$, the slope row is the second row of $(X^TK^{-1}X)^{-1}X^TK^{-1}$ [21]. Let ordered distinct log-times be $x_1<\cdots<x_N$. Write $\widehat H=\sum_l a_l\ln D_l$ with $\sum_l a_l=0$, $\sum_l a_lx_l=1$. For $c(x)=\ln C$, $S_j=\sum_{l\le j}a_l$, and $\Delta x_j=x_{j+1}-x_j$, summation by parts gives
\begin{equation}
\sum_l a_lc(x_l)=-\sum_{j=1}^{N-1}S_j[c(x_{j+1})-c(x_j)].
\end{equation}
Hence the exact support bound is
\begin{equation}
\sup_{|c'|\le b_j}|\mathrm{bias}|=\sum_{j=1}^{N-1}|S_j|b_j\Delta x_j.
\end{equation}
Equality is attained by a continuous piecewise-linear $c$ with derivative $-b_j\,\mathrm{sgn}(S_j)$. For constant $b$, $\kappa=\sum_j|S_j|\Delta x_j\ge1$ by considering $c(x)=bx$. For positive diagonal weights $p_l$, the fitted slope is a weighted average of pairwise secants with normalized weights proportional to $p_ip_j(x_j-x_i)^2$, which follows by expanding the weighted variance and covariance. Consequently $\kappa=1$ for diagonal weights. Correlated weights need not satisfy this: $(1/2,-2,3/2)$ at $(0,1,2)$ yield $\kappa=2$. For multiple fixed estimators with common profile, stack weight rows in $W$ and use $a=W^Tv$ in Eq.~(21) for any contrast $v$. This gives the support function of the joint bias set [22,23] and accounts for common systematic cancellation. Adaptive and nonlinear estimators require separate calibration.
\subsection{Finite-baseline bounds without a Gaussian profile}
For a centered circular nonnegative brightness distribution let $d\mu$ be its normalized radial flux measure, supported on $0\le\theta\le\Theta$, with an independent angular support bound $\Theta$. For spatial frequency $z=2\pi B_p/\Lambda>0$, the normalized signed real visibility is [24]
\begin{equation}
v(z)=\int J_0(z\theta)\,d\mu(\theta).
\end{equation}
Integrating $1-\cos y\ge0$ twice gives $1-y^2/2\le\cos y\le1-y^2/2+y^4/24$. Angular averaging, using $\langle\cos^2\phi\rangle=1/2$ and $\langle\cos^4\phi\rangle=3/8$, gives
\begin{equation}
1-\frac{z^2\theta^2}{4}\le J_0(z\theta)\le1-\frac{z^2\theta^2}{4}+\frac{z^4\theta^4}{64}.
\end{equation}
Writing $M_n=\int\theta^n\,d\mu$ and using $M_4\le\Theta^2M_2$,
\begin{equation}
\frac{z^2M_2}{4}\left(1-\frac{z^2\Theta^2}{16}\right)\le1-v(z)\le\frac{z^2M_2}{4}.
\end{equation}
For $z\Theta<4$ this implies the enclosure
\begin{align}
M_2&\ge\frac{4(1-v)}{z^2},\nonumber\\
M_2&\le\min\left[\Theta^2,\frac{4(1-v)}{z^2(1-z^2\Theta^2/16)}\right].
\end{align}
The bound is sufficient, not generally sharp. If $v\in[v_-,v_+]$, use $v_+$ on the lower bound and $v_-$ on the upper, intersecting with $[0,\Theta^2]$ and all simultaneous baseline bounds. Empty intersections flag inconsistency. Amplitude-only data without a known sign or normalized total flux do not meet the assumptions. With moment diameter $D_2^2=4\ln2 M_2$, positive moment intervals at two epochs give
\begin{align}
H_2&\ge\frac{\ln(M_{2,b}^-/M_{2,a}^+)}{2\ln(t_b/t_a)},\nonumber\\
H_2&\le\frac{\ln(M_{2,b}^+/M_{2,a}^-)}{2\ln(t_b/t_a)}.
\end{align}
The constant moment-to-FWHM factor cancels from these slopes. This encloses moment expansion, not the geometric edge. The support bound must be obtained independently of the inversion.
\section{A comparison phase can reduce density ambiguity}
Let $A_j=4-k_j\in[2,4]$ and impose an independent comparison-phase energy floor $e_j\ge-\lambda$, $0\le\lambda<1$, and $|k_i-k_j|\le\Delta k$. The floor restricts net loss; it is not a calculation of radiative loss. Equation (4) implies $A_j\ge\max(2,(1-\lambda)/r_j)$. The sharp target lower bound is
\begin{equation}
B=\max\left[2r_i-1,r_i\left(\frac{1-\lambda}{r_j}-\Delta k\right)-1\right].
\end{equation}
Comparison feasibility requires $4r_j\ge1-\lambda$. Choose $A_j=\max(2,(1-\lambda)/r_j)$ and $A_i=\max(2,A_j-\Delta k)$ to attain the minimum; $A_i=A_j=4$ attains the upper bound $4r_i-1$. Intersect with $[0,\infty)$ if an independent non-losing target condition holds. For $h_i\le3/4$ strict growth is possible by the pair term when
\begin{equation}
\Delta k<\frac{1-\lambda}{r_j}-\frac1{r_i}.
\end{equation}
For $h_i=0.72,h_j=0.65$, $r_i=0.44,r_j=0.30$, the lower bound is 0.467 for common density and no comparison loss; 0.247 for $\Delta k=0.5$; and 0.100 for $\Delta k=0.5,\lambda=0.1$. The critical $\Delta k$ at zero loss is 1.061. Figure 2 shows hypothetical sensitivities. A constant-energy wind phase has $h=3/4$ and an ISM phase $h=5/8$. Falsely imposing equal $k$ yields $e_i\ge1$ for the wind phase, whereas allowing $\Delta k=2$ restores zero. These are distinct similarity asymptotes, not a model of the transition; a smooth light curve cannot rule out density changes [13].
\begin{figure*}[t]
\centering\includegraphics[width=.9\textwidth]{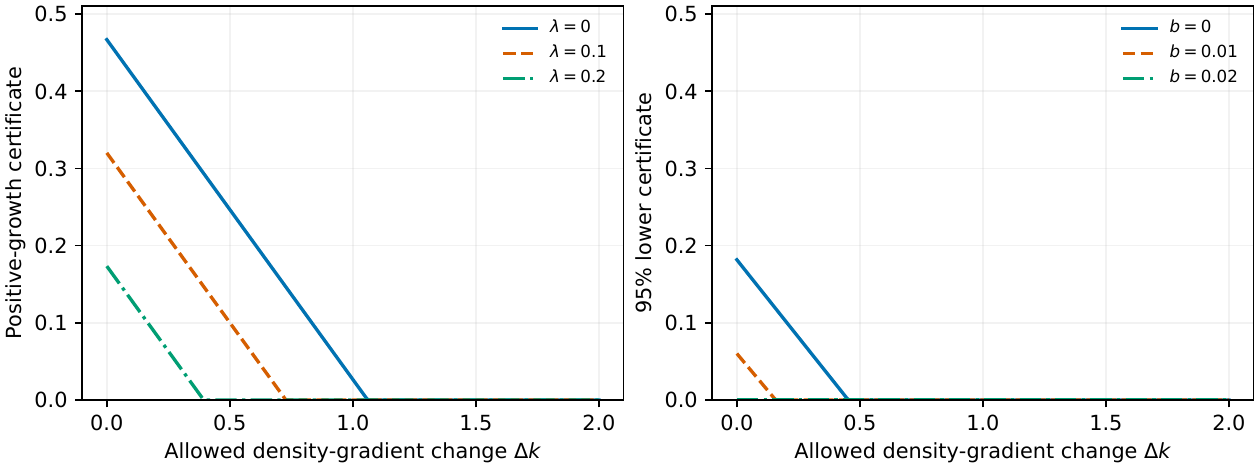}
\caption{Dependence of the two-phase test on density differences and permitted comparison energy loss (left), and morphology drift with illustrative statistical uncertainty (right). The positive part of the bound is a detection score, not a signed lower limit.}
\end{figure*}
\subsection{Precision requirements for the two-phase test}
For two prespecified Gaussian slope estimates with standard errors $\sigma_i,\sigma_j$, set $z=\Phi^{-1}(0.975)$, $r_i^-=2(\widehat H_i-z\sigma_i-b_i)-1$ and $r_j^+=2(\widehat H_j+z\sigma_j+b_j)-1$. For fixed correlated fits replace $b$ by the support bound (21). The union bound gives simultaneous coverage at least 0.95 regardless of correlation. Substitution into Eq.~(27) gives a conservative signed lower bound for positive compatible endpoints; intersect with the physical slope set at boundaries. An empty set means incompatibility. For common density and a non-losing comparison, a sufficient contrast criterion is
\begin{equation}
\widehat H_i-\widehat H_j>z(\sigma_i+\sigma_j)+b_i+b_j.
\end{equation}
At $\sigma_i=\sigma_j=0.01$ and $b_i=b_j=b$, a contrast of 0.07 requires $b<0.0154004$. With $b=0.01$, the density difference must be below 0.158 if $\lambda=0$, or $\lambda<0.0567$ for equal density. These are allowable design ceilings, not measured morphology properties. Appendix B discusses alternative procedures.
\begin{table}[t]
\caption{Illustrative two-phase energy bounds for slopes 0.72 and 0.65, equal standard errors, and equal drift allowances.}
\centering\begin{tabular}{cccc}\hline\hline
$\sigma_H$&$b$&$\Delta k,\lambda$&Signed lower $e$\\\hline
0&0&0,0&0.467\\
0.01&0&0,0&0.182\\
0.01&0.01&0,0&0.060\\
0.01&0.02&0,0&$-0.049$\\
0.01&0.05&0,0&$-0.315$\\\hline\hline
\end{tabular}
\end{table}
\section{Density-linked phase networks and mixed dynamical regimes}
\subsection{Sharp bounds on a graph of density restrictions}
For each phase suppose $e_j\ge q_j$ independently. Let edge length $d_{ij}\ge0$ constrain $|A_i-A_j|\le d_{ij}$. Write $D_{ij}$ for shortest-path distance, with $D_{ii}=0$ and infinite distance across components. Let $L_j=\max(2,(1+q_j)/r_j)$. If every $L_j\le4$, the exact minimal density and energy assignments are
\begin{equation}
A_i^-=\max_{j:D_{ij}<\infty}(L_j-D_{ij}),\quad e_i^-=r_i A_i^--1.
\end{equation}
Every admissible assignment satisfies $A_i\ge L_j-D_{ij}$ along paths. Conversely $A_i^-$ meets all local anchors and upper bounds. By the triangle inequality $D_{lj}\le d_{il}+D_{ij}$, so $L_j-D_{ij}\le d_{il}+L_j-D_{lj}$. Maximizing over $j$ gives $A_i^-\le A_l^-+d_{il}$, and reversing the edge gives the opposite inequality. Thus the envelope attains all coordinate minima simultaneously. This construction relates to the Lipschitz extension theorem [25]; it propagates algebraic restrictions, not an assertion of hydrodynamic attainability.
\subsection{Mixed relativistic and Newtonian asymptotes}
Use $e_j=(A_j+p_j)w_j-n_j$, where $w_j>0$ and $A_j+p_j>0$. For a spherical ultrarelativistic phase $(w,p,n)=(2h-1,0,1)$. A separately established Newtonian phase obeys $E\propto\rho R^3\dot R^2$, $t\simeq T$; thus $(w,p,n)=(h,1,2)$ and $e=(5-k)h-2$. Growth thresholds are $h>2/(5-k)$, i.e., 2/5 for $k=0$ and 2/3 for $k=2$. A nonspreading on-axis top-hat jet in the limit $\Gamma_{\rm sh}\theta_j\ll1$ has $R_\perp\simeq R\theta_j$ and negligible angular delay; if the same radial energy-per-solid-angle scaling applies, $(w,p,n)=(h,0,1)$. These asymptotes cannot simply be interchanged near transitions or for structured/off-axis jets [9,11,14,16,18,26].

Permit heterogeneous anchors $A_j\in[\underline A_j,\overline A_j]$. The lower anchor is $L_j=\max[\underline A_j,(q_j+n_j)/w_j-p_j]$, and the propagated upper anchor is $U_j^*=\min_l(\overline A_l+D_{jl})$. Feasibility holds exactly when $L_j\le U_j^*$ for each $j$. The lower envelope gives $e_i^-=(A_i^-+p_i)w_i-n_i$. For example, early and intermediate relativistic slopes 0.72 and 0.68 with a late Newtonian slope 0.43, non-losing comparison phases, and adjacent density differences at most 0.1 yield target lower bounds 0.178 from the intermediate phase and 0.519 from the late one. This is a hypothetical set of separately established regimes and density links.
\subsection{Two-sided bounds with slope intervals and dynamical discrepancies}
Suppose $e_j=(A_j+p_j)w_j-n_j+\epsilon_j$, with independent local boxes $w_j\in[l_j,u_j]$, $0<l_j\le u_j$, $\epsilon_j\in[\epsilon_j^-,\epsilon_j^+]$, $A_j\in[\underline A_j,\overline A_j]$, and $A_j+p_j>0$. Impose $q_j\le e_j\le Q_j$. At fixed $A_j$ the energy interval before intersection is
\begin{equation}
\left[(A_j+p_j)l_j-n_j+\epsilon_j^-,\ (A_j+p_j)u_j-n_j+\epsilon_j^+\right].
\end{equation}
It is filled by continuity on the connected rectangle. The local restrictions give the equivalent anchors
\begin{align}
L_j&=\max\left[\underline A_j,\frac{q_j+n_j-\epsilon_j^+}{u_j}-p_j\right],\\
U_j&=\min\left[\overline A_j,\frac{Q_j+n_j-\epsilon_j^-}{l_j}-p_j\right].
\end{align}
Absent floors and caps are represented by infinite endpoints. Propagate along shortest paths:
\begin{align}
A_i^-&=\max_{j:D_{ij}<\infty}(L_j-D_{ij}),\\
A_i^+&=\min_{j:D_{ij}<\infty}(U_j+D_{ij}).
\end{align}
Feasibility is equivalent to $A_i^-\le U_i$ for all $i$. Necessity follows along paths and sufficiency follows because the lower envelope meets all anchors and edges by the triangle inequality. The upper envelope is likewise feasible and componentwise maximal. The exact energy extrema are
\begin{align}
e_i^-&=\max[q_i,(A_i^-+p_i)l_i-n_i+\epsilon_i^-],\\
e_i^+&=\min[Q_i,(A_i^++p_i)u_i-n_i+\epsilon_i^+].
\end{align}
At either extremal density assignment, the phase-local slopes and discrepancies can attain the corresponding energy endpoint. Equivalently the feasible projection is the polytope [23] specified by the anchors, edges, floors, caps and
\begin{align}
e_j&\ge(A_j+p_j)l_j-n_j+\epsilon_j^-,\\
e_j&\le(A_j+p_j)u_j-n_j+\epsilon_j^+.
\end{align}
Projection onto an energy coordinate yields an interval. The original numerical study compared the formula with linear programming on 500 seeded graphs of 2--6 vertices with heterogeneous anchors, caps, floors, mixed laws and independent discrepancies. It reported 162 feasible and 338 infeasible configurations, with agreement in feasibility and maximum endpoint discrepancy $9.99\times10^{-16}$. The original records are not available in the current ancillary archive; this reported check should not be interpreted as a physical validation.
\section{Time-origin uncertainty in the certification budget}
A trigger time need not be the effective origin of a similarity law [2]. Let $0<\tau_1<\tau_2$ be nominal times, $t=\tau+\Delta$ true times, and $|\Delta|\le d<\tau_1$ an independently justified bound. Define
\begin{equation}
Q(\Delta;\tau_1,\tau_2)=\frac{\ln[(\tau_2+\Delta)/(\tau_1+\Delta)]}{\ln(\tau_2/\tau_1)}.
\end{equation}
For a phase secant the mean slope is $H_\tau=Q(\Delta)(h+g)$ with $|g|\le b$ in true time. Since $Q$ is positive and decreasing, set $Q_-=Q(d)$ and $Q_+=Q(-d)$. For positive endpoints $L=\widehat H_\tau-z\sigma_H$, $U=\widehat H_\tau+z\sigma_H$ of the nominal slope interval,
\begin{equation}
h_-=L/Q_+-b,\qquad h_+=U/Q_-+b.
\end{equation}
These endpoints are attained over the stated rectangular set before physical restriction. With $z=\Phi^{-1}(0.95)$ the single-phase drift ceiling is $b<L/Q_+-3/4$. For two phases use $z=\Phi^{-1}(0.975)$ with target lower endpoint $L_i$ and comparison upper endpoint $U_j$. Substitute $r_i^-=2(L_i/Q_{+,i}-b_i)-1$, $r_j^+=2(U_j/Q_{-,j}+b_j)-1$ into Eq.~(27) for compatible interior endpoints. With common density and non-losing comparison, the contrast condition is
\begin{equation}
b_i+b_j<\frac{L_i}{Q_{+,i}}-\frac{U_j}{Q_{-,j}}.
\end{equation}
Separate extremes are conservative for a shared origin offset. A joint minimization can tighten them. Auxiliary probabilistic bounds need their own joint error allocation. Table II uses exact secants; a first-order expansion is $Q=1-\Delta(1/\tau_1-1/\tau_2)/\ln(\tau_2/\tau_1)+O((\Delta/\tau_1)^2)$. A 5\% uncertainty at the first target epoch reduces the equal drift ceiling from 0.0154 to 0.00817.
\begin{table}[t]
\caption{Joint origin and morphology budget. Nominal source-frame intervals are 0.03--0.3 and 0.6--6 days, with $\widehat H_i=0.72$, $\widehat H_j=0.65$ and $\sigma_i=\sigma_j=0.01$. Hypothetical offsets; a negative ceiling excludes certification by this contrast test.}
\centering\begin{tabular}{rrr}\hline\hline
$d/\tau_{1,i}$&$d$ (s)&Equal $b$ ceiling\\\hline
0&0&0.015400\\
0.01&25.92&0.013964\\
0.03&77.76&0.011078\\
0.05&129.60&0.008173\\
0.10&259.20&0.000827\\
0.20&518.40&$-0.014271$\\\hline\hline
\end{tabular}
\end{table}
\subsection{Exact offset-dependent budget for fixed estimators}
Let $a_l$ be fixed weights normalized at nominal log-times ($\sum a_l=0$, $\sum a_l\ln\tau_l=1$), and $x_l(\Delta)=\ln(\tau_l+\Delta)$. The measured mean is $hQ_a(\Delta)+\sum_l a_l c(x_l(\Delta))$ with
\begin{align}
Q_a(\Delta)&=\sum_l a_l x_l(\Delta),\\
B_a(\Delta)&=b\sum_{j=1}^{N-1}|S_j|[x_{j+1}(\Delta)-x_j(\Delta)].
\end{align}
For each offset, the conversion term fills $[-B_a,B_a]$ by the piecewise-linear extremizers of Sec.~IV A and convex combinations. If $Q_a>0$ throughout and $[L,U]$ encloses the mean nominal slope, the exact algebraic bounds before physical restriction are
\begin{align}
h_{\rm lo}&=\min_{|\Delta|\le d}\frac{L-B_a(\Delta)}{Q_a(\Delta)},\\
h_{\rm hi}&=\max_{|\Delta|\le d}\frac{U+B_a(\Delta)}{Q_a(\Delta)}.
\end{align}
Extrema exist by continuity and compactness; the attainable set is an interval by connectedness. A nonpositive response cannot be handled by division. The secant formula must not be used unchanged for nonlinear or adaptive estimators. For a shared origin and independent phase-local secant biases the exact worst-case contrast before physical restrictions is
\begin{equation}
\min_{|\Delta|\le d}\left[\frac{L_i}{Q_i(\Delta)}-\frac{U_j}{Q_j(\Delta)}\right]-b_i-b_j.
\end{equation}
Separate extrema as in Eq.~(42) can only weaken the contrast. The original study reported 2,000 endpoint comparisons at 1,000 offset/design combinations against a linear program (maximum discrepancy $1.78\times10^{-15}$) and 250 sampled common-offset designs consistent with the rectangular envelope. These historical checks do not certify a continuous optimum or physically calibrate allowances, and their original trial records are not in the current archive. Shared profile restrictions may narrow the independent-phase bias box.
\section{Known-truth visibility-to-energy recovery}
To exercise the conditional inference chain, the synthetic radio source is qualitatively motivated by GRB 221009A [27]; times, baselines, noise and energy histories are not taken from that burst. Nominal phase intervals are 2--20 and 40--400 days, true common offset 0.07 day and supplied bound 0.10 day. Assume spherical decelerating similarity in both phases, common $k=1$, comparison $e_j=0$, and target $e_i=0.32$ ($h_i=0.72$) or $e_i=0$ ($h_i=2/3$). Phase normalizations are imposed independently. No continuous fluid solution or physical radio emissivity is inferred.

Set $C\propto t^{g_C}$ in each phase: $(g_{C,i},g_{C,j})=(0.004,-0.003)$ with $b=0.004$ for growth; $(0.075,0)$ with $b=0.075$, or $(0,0)$ with $b=0$ for the nulls. The large drift is deliberate. Initial angular diameters are 0.025 and 0.20 mas. Six baselines at each epoch use $a_{ml}=(x_l/D_{{\rm fid},m})^2$, $x_l=0.25,0.50,0.75,1.00,1.25,1.50$ and fiducial diameters $(0.025,0.13,0.20,0.94)$ mas. Generate log normalized visibilities $y_{ml}=-a_{ml}D_m^2+\epsilon_{ml}$ with independent Gaussian errors of known standard deviation $s$ and known total flux. This simplified likelihood does not represent real interferometer calibration and thermal noise.

At epoch $m$, fit $\widehat W_m=-\sum_l a_{ml}y_{ml}/\sum_l a_{ml}^2$ for $W_m=D_m^2$, with standard error $s/(\sum_l a_{ml}^2)^{1/2}$. Form four simultaneous two-sided intervals at critical value $\Phi^{-1}(1-0.05/8)$; the union bound gives at least 95\% coverage under the noise model. Positive squared-width endpoints yield nominal secant limits using opposite diameter endpoints. Propagate with Eq.~(41), intersect with $0<r<1$, and use the common-density comparison floor in Sec.~VI C. Nonpositive size endpoints or empty sets trigger abstention. Growth is certified only for a positive signed lower endpoint. The auxiliary physical constraints are supplied by construction. The comparator deliberately sets origin and morphology allowances to zero.
\begin{table*}[t]
\caption{Historical synthetic end-to-end experiment. Each row reports 5,000 noise realizations. The results are conditional on the stipulated models, not astronomical measurements. The independently reconstructed run has a different seed and is documented in the ancillary archive.}
\centering\begin{tabular}{lrrrrrr}\hline\hline
Case & True $e_i$ & $s$ & $b$ & Bounded positive & Ignored systematics & Median lower $e_i$\\\hline
Growth, precise &0.32&0.003&0.004&5000&5000&0.155\\
Growth, noisy &0.32&0.060&0.004&197&3891&$-0.082$\\
Null, evolving profile &0&0.003&0.075&0&5000&$-0.419$\\
Null, static profile &0&0.003&0&0&0&$-0.146$\\\hline\hline
\end{tabular}
\end{table*}
\begin{figure*}[t]
\centering\includegraphics[width=.86\textwidth]{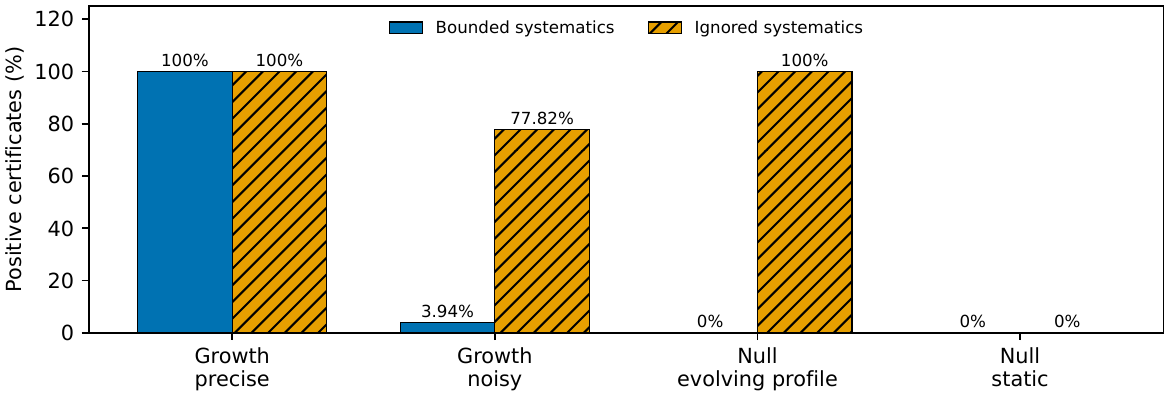}
\caption{Historical positive-certificate fractions across four synthetic scenarios, with supplied systematic bounds and with those bounds incorrectly set to zero. The high-drift null is a stress test, not a physical drift estimate. Figure reconstructed from Table III.}
\end{figure*}
In the historical 20,000-trial run, all feasible energy intervals contain the true exponent in the specified conservative designs. All 5,000 precise-growth trials and 197 noisy-growth trials (3.94\%) certify growth; the other 4,803 noisy cases are non-certifications, not false positives. The evolving null is falsely certified in every trial when systematics are ignored and in none when bounded. The static null is a control. Removing the comparison floor leads to no single-phase certificates in these trials; without the morphology allowance the test is unevaluated. The reported simultaneous squared-width coverage counts were 4,735, 4,749, 4,729 and 4,744, compared with expected $(1-0.05/4)^4\simeq0.95093$ or 4,755 trials (binomial standard deviation 15.27). The largest deviation is 1.68 standard deviations. These outcomes do not show that a real GRB satisfies the auxiliary conditions.

The original trial records are unavailable in the current archive. An independent reconstruction of the 20,000-trial experiment is included in the ancillary research archive; it gives 183 rather than 197 noisy-growth certificates, with the same qualitative conclusions. The reconstructed trial intervals and seeded code do not reproduce the original seed-specific counts exactly.
\section{Observability and discussion}
Numerical checks of the algebra do not establish physical calibration. For two independent diameters separated by a time factor $F$ with small equal fractional errors $s_D$, $\sigma_H\simeq\sqrt2s_D/\ln F$. Thus $\sigma_H=0.01$ requires $s_D=0.0163$ over a decade or 0.00980 over a factor of four. For Gaussian normalized visibility [19,20] $V/S=\exp(-x)$, $x=(\pi B_pD/\Lambda)^2/(4\ln2)$, the optimistic known-flux requirement is $S/\sigma_V\gtrsim e^x/(2xs_D)$, minimized at $x=1$ and about 83 at decade precision. For fixed positive-definite covariance $K$, flux and size score vectors $u=V$, $v=-2xV$ yield the size information after eliminating flux
\begin{equation}
I_{D|S}=v^TK^{-1}v-\frac{(u^TK^{-1}v)^2}{u^TK^{-1}u}.
\end{equation}
It vanishes when all baselines have the same $x$. More samples at a single effective baseline do not identify both flux and diameter. The sensitivity estimates are conditional on the simplified known-flux model, not facility forecasts.

The bounds exclude signs of $e$ over the admissible physical model set without selecting one unique forward model. Physical forward modeling may be more powerful when its assumptions are reliable. The main challenge is to justify the density link, comparison energy floor and morphology and dynamics allowances. Broadband inference depends on microphysical and geometric assumptions; the uncertainty in those assumptions must be propagated [3,28,29]. Density inferred from the same size data is not an independent anchor.
\subsection{An independent comparison-phase protocol}
Before fitting image widths, select target and comparison intervals and use auxiliary broadband data (excluding sizes and visibilities) to establish an admissible set of density indices and comparison energies. Permit density and energy evolution, vary electron acceleration and microphysics, jet geometry and extinction within justified ranges. A closure-compatible light curve, assumed ISM/wind label or constant-energy fit alone does not justify the floor. Use the supremum of $|k_i-k_j|$ over retained models as $\Delta k$, not the difference between best fits. At true endpoints $t_a,t_b$, independent simultaneous energy bounds $0<E_a^+<\infty$, $E_b^->0$ imply
\begin{equation}
e_j\ge\frac{\ln(E_b^-/E_a^+)}{\ln(t_b/t_a)}.
\end{equation}
This constrains a secant, which is a similarity exponent only in a justified phase. If independent energetics bound energy removal by $f E(t_a)$, $0\le f<1$, and deposition is nonnegative, $E(t_b)\ge(1-f)E(t_a)$ gives $\lambda=-\ln(1-f)/\ln(t_b/t_a)$. Bolometric radiated energy contributes only if conventions and geometry match and unobserved radiation and other sinks are bounded. X-ray fluence alone cannot bound total loss. Envelope the true time ratio when the origin is uncertain. If auxiliary constraints are insufficient or incompatible, report the comparison unevaluated; statistical auxiliary intervals need joint error allocation. This is a proposed protocol, not an executed calorimetric measurement. Appendix B gives confidence alternatives [30,31] and Appendix C discusses refreshed ejecta [32].

\section{Chromatic morphology and false energy-growth certification}
\label{sec:chromatic}
The width-to-edge ratio depends on the radiation regime even when the shock obeys a constant-energy similarity solution. Frequency-dependent afterglow images and smooth synchrotron breaks are established results [5,7,33]; here we quantify their implications for conditional energy-sign inference. The following exercise is an analytic Blandford--McKee (BM) radiation calculation, not independent hydrodynamic validation. It assumes spherical, ultrarelativistic, adiabatic dynamics, fixed microphysical fractions, an isotropic uncooled electron distribution, and optically thin emission. The initial injection-break calculation excludes cooling and absorption; separate restricted extensions below examine those transitions. Jets require additional calibration.

\subsection{Retarded emission and chromatic response}
Let $R_l$ and $\Gamma_l$ be the on-axis shock radius and Lorentz factor at photon arrival time $t$. Set $y=R/R_l$, $A=2(4-k)$, $G^2=y^{k-3}$ and use the leading-order similarity coordinate $\chi$. The equal-arrival domain is $0<y\leq 1$ and $1\leq\chi\leq y^{-(4-k)}$. With $\rho'$ and $P'$ denoting dimensionless proper density and pressure, the BM profiles are
\begin{align}
 \rho'&=G y^{-k}\chi^{-(10-3k)/[2(4-k)]},\\
 P'&=G^2 y^{-k}\chi^{-(17-4k)/[3(4-k)]}.
\end{align}
Constant factors have been absorbed into the local shock normalizations. Define $g^2=G^2/(2\chi)$ and $a_y=(y^{-1}-\chi y^{3-k})/A$. The Doppler factor in units of $\Gamma_l$ is $\mathcal D=2g/(1+2g^2a_y)$. The normalized projected radius is
\begin{equation}
 u^2=\frac{y-\chi y^{5-k}}{y_*-y_*^{5-k}},\qquad y_*=(5-k)^{-1/(4-k)}.
\end{equation}
With $B'\propto\sqrt{P'}$ and $\gamma_m\propto P'/\rho'$, the local observed characteristic frequency relative to its on-axis shock value is $s=(\mathcal D/\sqrt{2})\sqrt{P'}(P'/\rho')^2$. In this convention the on-axis value uses pitch angle $\pi/2$. For $x=\nu/\nu_{m,l}$, the normalized brightness measure on the equal-arrival surface has density proportional to
\begin{equation}
 W S(x/s)\,d\chi\,dy,\quad W=\frac{y^2}{G^2}\mathcal D^2\rho'\sqrt{P'}.
\end{equation}
We use either a continuous broken power law with slopes $1/3$ and $-(p-1)/2$, or the smooth optically thin synchrotron kernel. For fixed pitch angle the power-law-electron integral is proportional to
\begin{equation}
 S_0(v)=\frac{p-1}{2}v^{-(p-1)/2}\int_0^v z^{(p-3)/2}F(z)\,dz,
\end{equation}
where $F(z)=z\int_z^\infty K_{5/3}(w)dw$. The isotropic pitch-angle average is $S(v)=\int_0^1\sqrt{1-\mu^2}\,S_0(v/\sqrt{1-\mu^2})d\mu$. Radiative electron cooling is not included.

Write $\langle\cdot\rangle_x$ for the flux-weighted mean and $\alpha_{\rm loc}=d\ln S(x/s)/d\ln x$. With $C_M=D_M d_A/R_\perp$ for angular FWHM $D_M$, the moment-matched Gaussian conversion obeys $C_M^2=4\ln2\langle u^2\rangle_x$ (the moment here is the radial, two-dimensional moment). Differentiation of the normalized weights gives
\begin{equation}
 \frac{d\ln C_M}{d\ln x}=\frac{\operatorname{Cov}_x(u^2,\alpha_{\rm loc})}{2\langle u^2\rangle_x}.
\end{equation}
For constant-energy BM dynamics, $\nu_{m,l}\propto t^{-3/2}$ for every $k$ considered. Thus at fixed observing frequency the signed moment drift is $g_M=(3/2)\,d\ln C_M/d\ln x$. This is a chromaticity test: within the stated similarity model, simultaneous size measurements at nearby frequencies and matched dimensionless resolution can constrain the spectral contribution to temporal width drift. It is not model-independent for evolving dynamics or microphysics.

For known total flux and matched dimensionless coverage, $V(q)=\langle J_0(qu)\rangle_x$ and the fitted Gaussian conversion is
\begin{equation}
 C_G^2=-16\ln 2\frac{\sum_j q_j^2\ln V(q_j)}{\sum_j q_j^4}.
\end{equation}
We use positive first-lobe visibilities with $q_j/Q\in\{1/4,\,1/2,\,3/4,\,1\}$ and $Q=0.8,\,1.6,\,2$. Here $g_G=(3/2)\partial_{\ln x}\ln C_G$ at fixed $Q$. For fixed physical baselines and observing frequency the local derivative is instead $g_{G,B}=g_G+h\partial_{\ln Q}\ln C_G$, with $h=(5-k)/[2(4-k)]$. This additional term reflects changing resolution, not intrinsic spectral evolution.

\subsection{Numerical results}
The grid uses five density indices (0, 0.5, 1, 1.5, 2) and four electron indices (2.1, 2.3, 2.6, 3.0), two emissivity prescriptions, three baseline sets, and 401 logarithmically spaced values of $x$ from $10^{-4}$ to $10^4$ (48,120 rows, not independent observations). We integrate with Gauss--Legendre quadrature in $\ln y$ and normalized $\ln\chi$, compressing the weights on a log-frequency grid. The coarse and fine runs use $240\times64$ and $480\times128$ nodes, $y_{\min}=10^{-4},10^{-5}$ and log-frequency spacings 0.012 and 0.006. For $p=2.3$ and $k=0,2$, an additional $960\times256$ refinement with $y_{\min}=10^{-6}$ and spacing 0.003 changes the smooth-kernel $g_G$ by at most $1.38\times10^{-6}$. Direct uncompressed quadrature at 14 points differs in $g_G$ by at most $2.11\times10^{-7}$. Across the full grid the maximum coarse--fine smooth-kernel drift discrepancy is $3.65\times10^{-6}$; the corresponding sharp-break derivative is less well converged (0.00404). These are numerical comparisons, not rigorous error bounds or independent radiation-code validation. The synchrotron kernel interpolation and pitch quadrature are held fixed across the geometric refinements.

\begin{figure*}[t]
\centering
\includegraphics[width=0.88\textwidth]{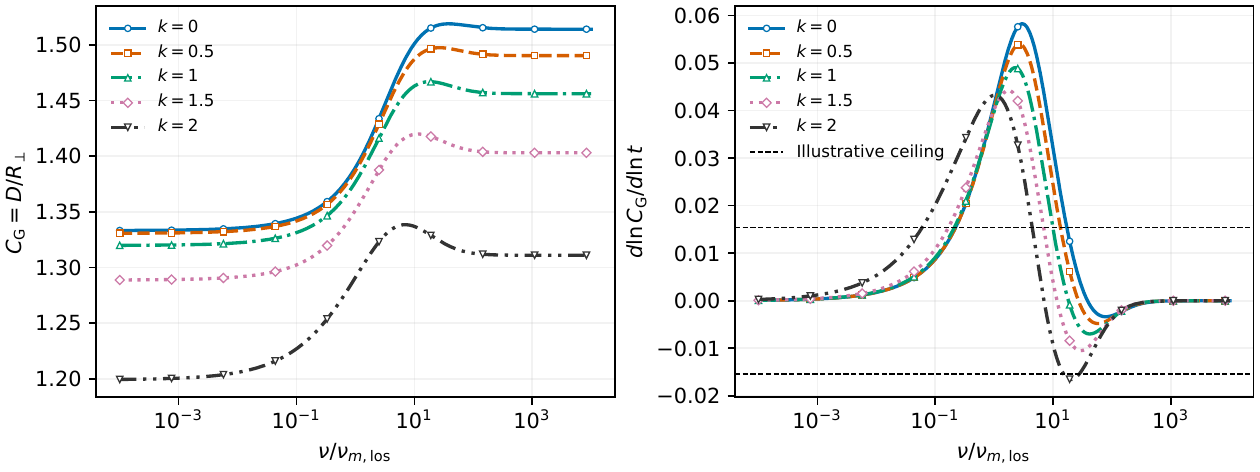}
\caption{Width conversion and signed spectral drift for the smooth emissivity, $p=2.3$ and $Q=1.6$. The dashed lines show the illustrative $\pm0.0154$ drift tolerance, not a universal physical threshold. The frequency is normalized to the on-axis characteristic frequency; curves do not refer to a specified observing band or observed GRB.}
\label{fig:chromatic}
\end{figure*}
\begin{figure*}[t]
\centering
\includegraphics[width=0.88\textwidth]{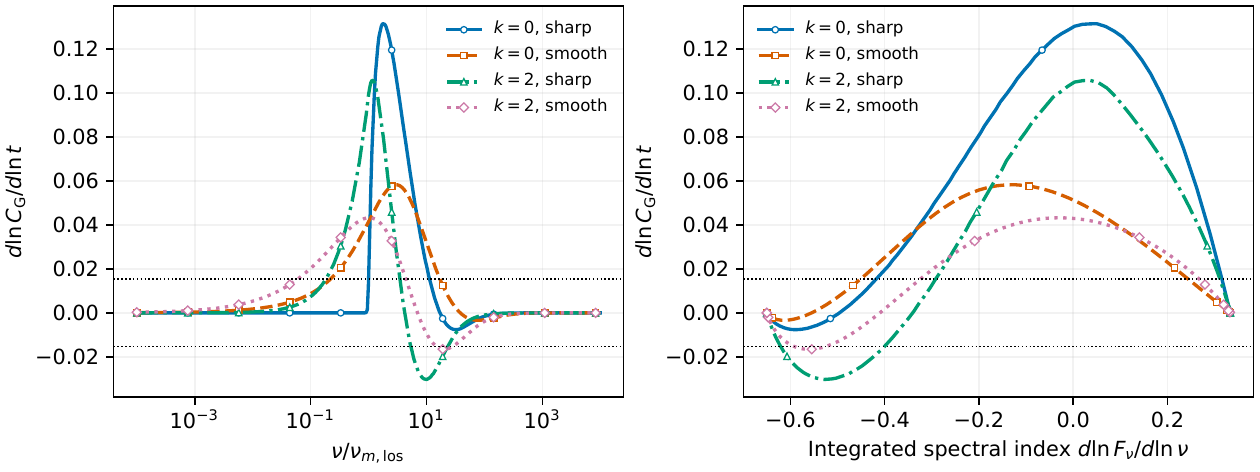}
\caption{Comparison of broken-power-law and smooth-kernel emissivities for $k=0,2$, $p=2.3$ and $Q=1.6$, against normalized frequency (left) and the integrated spectral index (right). The dashed tolerance is an illustrative two-phase design requirement.}
\label{fig:kernel-comparison}
\end{figure*}
\begin{figure*}[t]
\centering
\includegraphics[width=0.88\textwidth]{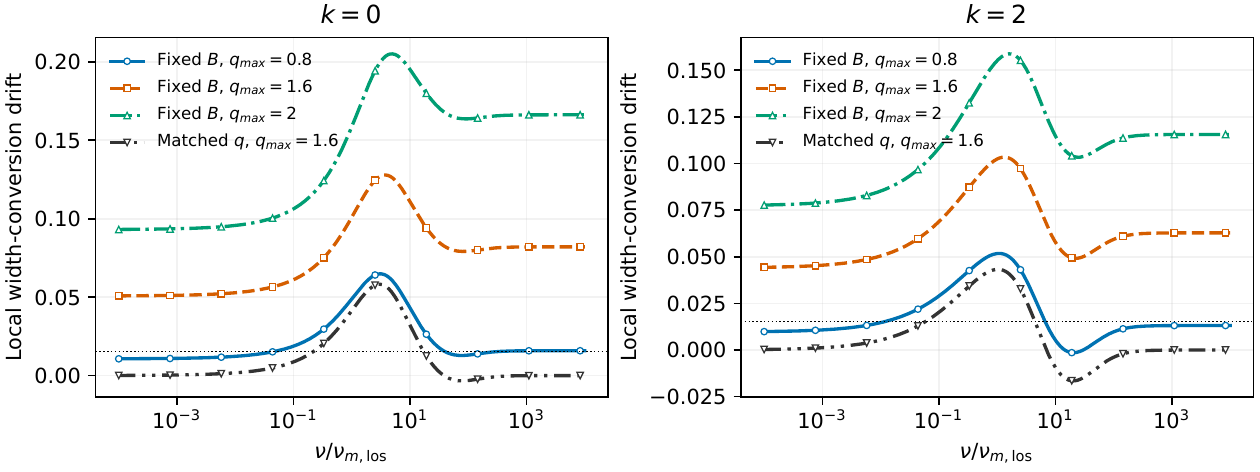}
\caption{Instantaneous conversion drift at fixed physical baseline for three dimensionless baseline sets evaluated locally along the frequency sweep. The matched-$Q$ result is shown for comparison; fixed-baseline curves are not finite-interval observing tracks.}
\label{fig:baseline-effect}
\end{figure*}

\begin{table}[t]
\centering
\caption{Peak sampled absolute Gaussian drift at $p=2.3$, $Q=1.6$.}\label{tab:peak-drift}
\setlength{\tabcolsep}{8pt}
\begin{tabular}{rcc}
\hline\hline
$k$ & Broken power law & Smooth kernel\\\hline
0.0 & 0.13141 & 0.05825\\
0.5 & 0.12784 & 0.05392\\
1.0 & 0.12261 & 0.04902\\
1.5 & 0.11497 & 0.04423\\
2.0 & 0.10570 & 0.04323\\
\hline\hline
\end{tabular}
\end{table}
Table~\ref{tab:peak-drift} summarizes the peak drift for $p=2.3$. Figures~\ref{fig:chromatic} and \ref{fig:kernel-comparison} illustrate the frequency-dependent conversion and the kernel comparison. The smooth kernel reduces the sampled peak drift relative to the sharp approximation but does not eliminate it. For the full smooth grid the largest sampled $|g_G|$ is 0.08138, at $k=0$, $p=3$, $Q=2$; for moment widths it is 0.05968. Figure~\ref{fig:baseline-effect} illustrates the resolution term. With a fixed physical baseline set the maximum sampled local $|g_{G,B}|$ is 0.23200, conditional on the instantaneous first-lobe coverage. The latter is not a finite-interval drift prediction. Even a fixed spectral segment may exhibit a nonzero resolution term. The frequency sweep covers the full injection-break transition; it should not be interpreted as a direct repeat of a finite Lorentz-factor run restricted to one break placement.

\subsection{A physical null example}
Take the constant-energy wind solution ($k=2$), $p=2.3$, matched $Q=1.6$, known origin, and a decade-long interval with starting $x=0.114815$ (selected on the grid to maximize the absolute secant). The smooth kernel yields a signed width-conversion secant $g_{\rm sec}=0.034866$. Therefore $H=0.75+g_{\rm sec}=0.784866$ despite true $e=0$. Treating $H$ as the geometric slope would give the spurious nominal lower energy exponent $4H-3=0.13947$ before statistical uncertainty. The single-phase signed lower limit $4(\widehat H-z_{0.95}\sigma_H-b)-3$ has positive sign with probability
\begin{equation}
 P_{\rm false}=\Phi\!\left[\frac{g_{\rm sec}-b}{\sigma_H}-z_{0.95}\right]
\end{equation}
under stipulated Gaussian slope noise and $\sigma_H=0.01$. Setting $b=0$ yields 96.72\%; incorrectly borrowing $b=0.0154$ (a two-phase design ceiling, not a physical allowance) yields 61.86\%; supplying the exact secant as the allowance gives 5\%. These are analytic conditional probabilities in a deliberately selected model, not observed false-positive rates. No look-elsewhere inference is performed. The demonstration highlights why even a precise expansion measurement and known energy-conserving dynamics cannot justify a positive certificate if morphology drift is ignored.

The conditional chromatic response provides a target for future multi-frequency VLBI and broadband spectral measurements. An actual certificate still requires independently justified geometry, density, energy and systematic allowances, a calibrated measurement likelihood, and a physical treatment of cooling, absorption and time-dependent fluid evolution. The present result establishes a counterexample within the specified radiation model; it does not establish a universal calibration of $b$ or certify growth in any observed GRB.

\subsection{Finite multi-frequency diagnostic}
The differential chromaticity relation can be turned into a finite-interval test without approximating a decade-long drift by a local derivative. In the one-break model let $F=t_b/t_a>1$ and $t_*=\sqrt{t_a t_b}$. Choose two simultaneous frequencies $\nu_\pm=\nu F^{\pm3/4}$ at $t_*$. Because $\nu_{m,l}\propto t^{-3/2}$, their normalized frequencies coincide with those of the two temporal endpoints. For the same dimensionless baseline coverage and the same width estimator,
\begin{equation}
 g_{\rm sec}=\frac{\ln[D(t_*,\nu_+)/D(t_*,\nu_-)]}{\ln F}.
 \label{eq:matchedfreq}
\end{equation}
The geometric size at $t_*$ cancels. Hence subtracting this measured contrast from the temporal width secant removes the injection-break morphology drift in the stipulated model. If the fractional width errors are independent and small, each with standard deviation $s_D$, the additional standard error is $\sqrt{2}s_D/\ln F$. Correlations between temporal and spectral measurements must be included if present. Matching dimensionless spatial frequencies requires baselines inversely proportional to observing frequency at one epoch; equal physical baselines are not sufficient. Unknown absolute edge radius cancels from the requirement of matching relative dimensionless coverage.

For a simultaneous frequency ratio $R$ different from $F^{3/2}$, the approximation $\widetilde g=(3/2)\ln(D_+/D_-)/\ln R$ uses a different normalized-frequency interval, even if centered at the correct geometric-mean frequency. We evaluated this approximation using the saved smooth-kernel grid for all 60 combinations of $k,p,Q$, three temporal spans and four frequency ratios (720 design rows, each spanning many starting frequencies). In the exact-ratio case the largest numerical residual is $8.33\times10^{-17}$, a check of the identity using the same interpolant, not an independent physical test. For $R=2$, the maximum absolute drift error is 0.00158, 0.00898 and 0.02143 for $F=2,4,10$, respectively. A narrow-band slope cannot generally replace the finite spectral contrast across a wide time interval. In particular the decade residual can exceed the illustrative 0.0154 tolerance. These maxima are over the sampled model grid, not over real bursts.

In a multi-break model let $x_i=\nu/\nu_i(t)$ and $C=C(x_m,x_c,x_a,Q)$ for fixed microphysics and similarity geometry. At matched coverage,
\begin{align}
 g_C&=-\sum_i a_i\partial_{\ln x_i}\ln C,\\
 \left.\partial_{\ln\nu}\ln C\right|_t&=\sum_i\partial_{\ln x_i}\ln C,
\end{align}
where $a_i=d\ln\nu_i/d\ln t$. For slow-cooling adiabatic BM with $\nu_a<\nu_m<\nu_c$, $a_m=-3/2$, $a_c=(3k-4)/[2(4-k)]$, and $a_a=-3k/[5(4-k)]$ [33,34]. The different time exponents mean that one measured spectral size derivative cannot isolate the temporal correction if several breaks contribute. This is an additional identifiability restriction, not a failure of the algebraic bounds. Broadband spectra and a model that separates the contributing breaks are needed before the single-break correction is applied.

\subsection{Cooling-break extension on analytical BM flows}
We separately test the high-frequency cooling transition with the same spherical BM geometry and isotropic synchrotron kernel. Following the synchrotron and adiabatic cooling prescription of Ref.~[33], write $T$ for lab time, $T_s$ for the time at which a fluid element crossed the shock, and $a(T)=[n'(T)/n'(T_s)]^{1/3}$. The electron equation is $d\gamma/dT=\gamma\,d\ln a/dT-A(T)\gamma^2$, with $A=\sigma_T B'^2/(6\pi m_e c\gamma_f)$ and downstream fluid Lorentz factor $\gamma_f$. The solution is $\gamma=a\gamma_s/[1+\gamma_s\int_{T_s}^T A(T')a(T')dT']$. In leading-order BM, $T/T_s=\chi^{1/(4-k)}$ and the adiabatic density scales as $n'\propto T^{-(13-2k)/2}$ along an element. Thus
\begin{equation}
 \gamma_{\max}^{-1}=A(T)T\frac{\chi^{(19-2k)/[3(4-k)]}-1}{(19-2k)/3}.
\end{equation}
If $\gamma_{m,\mathrm{ad}}$ denotes the adiabatically evolved injection cutoff, an electron injected at $\eta\ge1$ times that cutoff evolves to $\gamma=\eta\gamma_{m,\mathrm{ad}}/(1+\eta\gamma_{m,\mathrm{ad}}/\gamma_{\max})$. We integrate the single-electron emissivity over the conserved injection measure $(p-1)\eta^{-p}d\eta$ and over the equal-arrival domain. This includes downstream synchrotron losses in the emissivity, but assumes they do not modify the adiabatic fluid and neglects inverse Compton losses.

\begin{figure*}[t]
\centering
\includegraphics[width=0.88\textwidth]{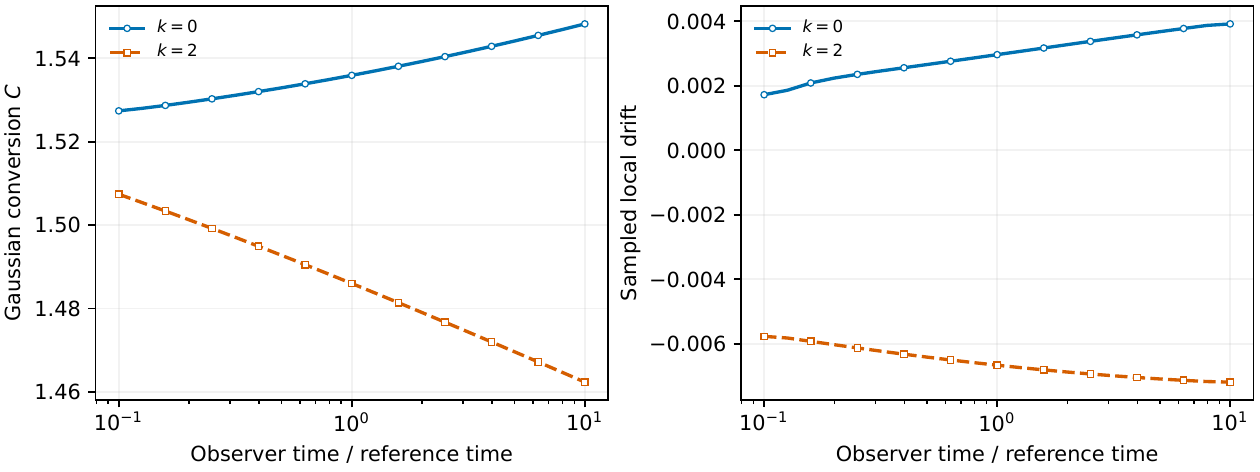}
\caption{Optically thin synchrotron cooling pilot on analytical BM flow, at a fixed observing frequency and matched dimensionless coverage. Time is relative to the defined cooling-scale epoch. The plotted drift is a finite-difference derivative, not a calibrated systematic bound.}
\label{fig:cooling}
\end{figure*}

The pilot fixes $p=2.3$, $Q=1.6$, $k=0,2$, and at reference time $t_0$ sets the observing frequency equal to the on-axis cooling scale (defined with $\gamma_{c,l}=1/[A_lT_l]$), with $\gamma_{c,l}/\gamma_{m,l}=100$. We evolve at fixed frequency over $0.1\le t/t_0\le10$, with $\nu/\nu_{m,l}=10^4(t/t_0)^{3/2}$ and $\gamma_{m,l}/\gamma_{c,l}=0.01(t/t_0)^{-2/(4-k)}$. The sampled Gaussian-conversion drift spans 0.00172--0.00392 for $k=0$ and $-0.00719$ to $-0.00577$ for $k=2$ (Fig.~\ref{fig:cooling}). These are finite sampled derivatives in one design; in particular cooling can have either sign depending on density, and the wind example gives negative rather than false-positive growth drift. Three resolutions (64 by 32 by 40, 128 by 64 by 64, and 240 by 120 by 96 quadrature nodes in log radius, normalized log similarity coordinate and log injected energy) give maximum differences between the two finest runs of $3.67\times10^{-7}$ in $C_G$ and $1.98\times10^{-6}$ in the sampled drift. The uncooled high-frequency limit reproduces the preceding kernel computation to within $10^{-6}$ in $C_G$. The derivative sampling, kernel approximation and neglected radiative feedback have not been independently calibrated.

\subsection{Low-frequency self-absorption extension}
As a separate controlled calculation, consider uncooled slow-cooling electrons and frequencies asymptotically below the local injection frequency. In this limit the lab-frame emissivity and absorption coefficient, up to epoch-dependent factors, are $j\propto\mathcal D^{5/3}\rho'B'^{2/3}\gamma_m^{-2/3}$ and $\alpha\propto\mathcal D^{2/3}\rho'B'^{2/3}\gamma_m^{-5/3}$, respectively [34]. For each projected radius $u$, the retarded ray runs between the two roots of $y-y^{5-k}=u^2(y_*-y_*^{5-k})$; on the ray $\chi=[y-u^2(y_*-y_*^{5-k})]/y^{5-k}$. The intensity shape is obtained by integrating $j\exp[-\tau_*\int_y^{y_{\rm front}}\alpha\,dy']$ along each ray with zero incident intensity. Here $\tau_*$ is a dimensionless opacity normalization, not the optical depth of an individual ray. At fixed physical frequency, BM scalings give $\tau_*\propto t^{-k/(4-k)}$. We integrate transfer through piecewise constant cells with exact exponential attenuation and form visibilities by radial quadrature.

\begin{figure*}[t]
\centering
\includegraphics[width=0.88\textwidth]{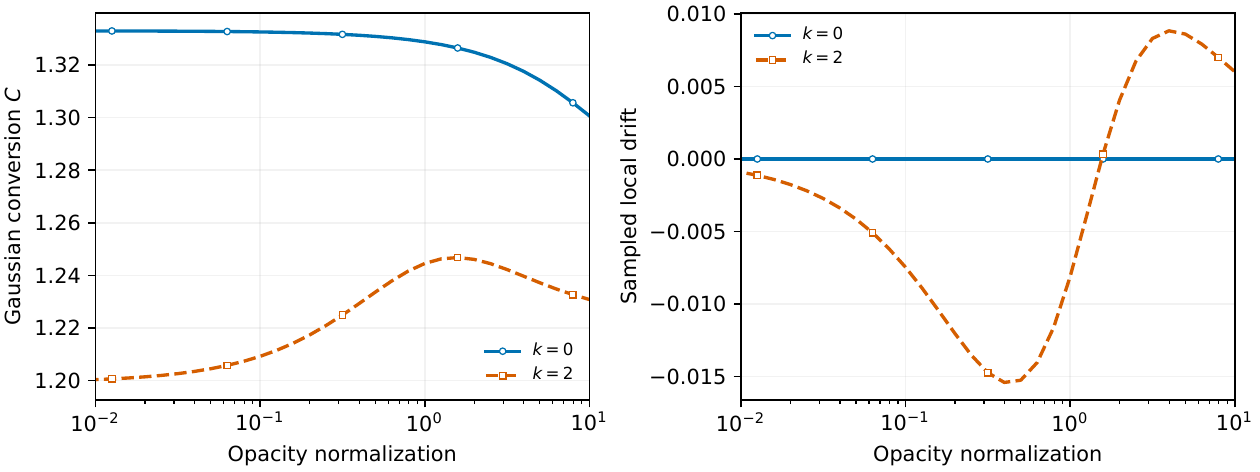}
\caption{Retarded-ray transfer in the isolated low-frequency absorption limit. Left: Gaussian conversion against opacity normalization; right: signed temporal drift for fixed frequency. The uniform-medium opacity does not evolve in this asymptote; no observed source is fitted.}
\label{fig:absorption}
\end{figure*}

For $Q=1.6$, three resolutions of 80 by 300, 160 by 600 and 320 by 1200 radial/ray cells were evaluated over 71 opacity samples. On $0.01\le\tau_*\le10$ the two finest resolutions differ by at most $2.32\times10^{-4}$ in $C_G$ and $7.39\times10^{-5}$ in sampled drift. The optically thin limit at $\tau_*=10^{-4}$ agrees with the low-frequency smooth-kernel widths to about $1.1\times10^{-4}$ or better. In the uniform medium the opacity normalization is constant in time, so the matched-coverage drift vanishes in this asymptote. In the wind model the sampled drift spans $-0.01540$ to $+0.00883$ over the stated opacity range (Fig.~\ref{fig:absorption}). The latter is a positive drift at constant energy, though its physical relevance depends on the isolated low-frequency break assumption. This test uses asymptotic emission and absorption, not general transfer through overlapping breaks or a cooled electron population. Neither it nor the cooling pilot supplies a universal bound.

\section{Observational applicability: published VLBI measurements}
\label{sec:obs-applicability}
We examine whether selected published radio-interferometric size measurements permit the prerequisites of the conditional energy-sign test to be established. The following is a descriptive reanalysis of reported Gaussian diameters, not a new reduction of interferometric visibilities. The Gaussian width slope $H$ is distinguished from the geometric edge slope $h$. We use observer-frame times in days; a constant redshift rescaling does not change a log-time slope.

\subsection{GRB 030329}
Four selected resolved diameters at 25, 83, 217 and 806 days are $0.065\pm0.022$, $0.172\pm0.043$, $0.176\pm0.080$ and $0.347\pm0.090$ mas, respectively [35--37]. We fit $D=A(t/100\,\mathrm{d})^H$ by weighted least squares in diameter, taking the quoted errors as independent Gaussian standard deviations. At fixed $H$, with $x_n=(t_n/100\,\mathrm{d})^H$, the fitted amplitude is
\begin{equation}
 A(H)=\frac{\sum_n x_n D_n/\sigma_n^2}{\sum_n x_n^2/\sigma_n^2}.
\end{equation}
The descriptive fit gives $H=0.449$, $\chi^2=1.311$ for two residual degrees of freedom, and a nominal profile interval $[0.236,0.669]$ using $\Delta\chi^2=3.84$. This interval is not a calibrated small-sample coverage statement. The central two-epoch secants for 25--83 and 217--806 days are 0.811 and 0.517. Neither two-point fit has residual degrees of freedom, and the late observations probe the transition toward nonrelativistic dynamics. These secants cannot be identified as two established spherical ultrarelativistic similarity phases. We therefore do not substitute them into the energy-sign certificate.

\subsection{GRB 221009A}
The reported global Gaussian-width expansion slopes are $0.69^{+0.13}_{-0.14}$ in the 2024 study and $0.52^{+0.14}_{-0.12}$ in the 2026 preprint [27,38]. The later fit combines the new measurements with previous 5 and 8 GHz measurements; the two slopes are not independent phase estimates. The selected 5 GHz diameters at 231 and 391 days are $0.31\pm0.04$ and $0.68^{+0.12}_{-0.17}$ mas, and the 750-day 95\% upper limit is 0.94 mas. The upper limit is not treated as a detection. No independent bound on morphology drift, common density, or comparison-phase energy loss is established by these measurements alone. A lower width slope than the spherical ultrarelativistic constant-energy interval is not evidence of energy loss unless the applicable geometry and dynamical regime have first been established.

\begin{figure*}[t]
\centering
\includegraphics[width=0.88\textwidth]{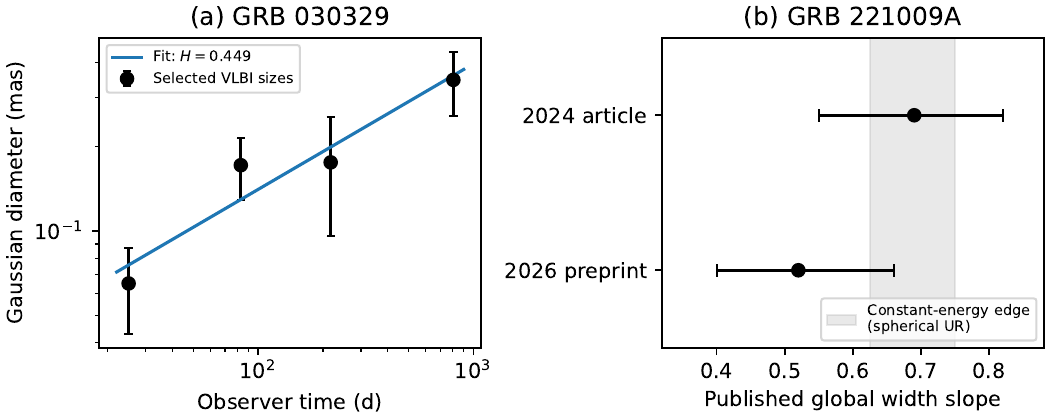}
\caption{Descriptive comparison of selected published VLBI measurements. (a) Four selected diameters of GRB 030329 and the weighted diameter fit. (b) Reported global width slopes of GRB 221009A, which share data. The shaded interval applies to the spherical ultrarelativistic constant-energy geometric edge for $0\le k\le2$, not to arbitrary measured brightness widths. Neither panel establishes an energy-growth detection.}
\label{fig:obs-vlbi}
\end{figure*}

\subsection{Eligibility and interpretation}
Figure~\ref{fig:obs-vlbi} summarizes the selected VLBI examples. An earlier targeted literature screen of 12 candidate bursts included these examples, other resolved or unresolved radio sources, scintillation-derived sizes and the off-axis event GRB 170817A. It is a targeted literature screen, not a complete GRB population sample. The present archive contains the two VLBI examples and a recovered summary of the candidate screen, but not the full eligibility records. No candidate in the earlier limited screen was reported to have a demonstrated pair of appropriate similarity phases together with independent density, energy and morphology restrictions. The present examples therefore remain unevaluated for a positive energy certificate. This outcome does not imply constant energy or exclude injection. It identifies the observational and physical information missing from current selected measurements, and illustrates why a measured expansion law alone cannot resolve the inverse problem. The known-truth synthetic exercise remains distinct from this descriptive observational assessment.

\section{Conclusions}
The central result of this work is that apparent image expansion is not by itself a reliable certificate of net forward-shock energy growth. Established spherical relativistic similarity and edge geometry imply the sharp interval $4h-3\le e\le8h-5$ under the stated density restriction; a measured brightness width need not have slope $h$. Density-linked phases, independent energy floors and caps, mixed asymptotes, and the exact swept-mass and normalization identity extend the algebraic framework beyond a single idealized phase. The finite-baseline moment enclosure, attainable fixed-estimator bias bound and time-origin propagation specify how systematic allowances enter a conditional confidence procedure. In the illustrative two-phase design a 5\% origin uncertainty reduces the equal drift tolerance from 0.0154 to 0.00817. These are design ceilings, not physical calibrations.

The smooth synchrotron injection-break calculation makes the ambiguity concrete. At matched coverage a selected constant-energy wind model has a positive decade conversion secant of 0.03487 and apparent nominal lower exponent 0.13947 if morphology is ignored. Under the specified Gaussian slope-error model, the resulting false-positive probability is 96.7\%. This is a conditional counterexample, not a population false-positive rate. The finite simultaneous-frequency contrast provides an exact correction within the one-break similarity model, but different cooling and absorption time scalings prevent its model-independent extension to overlapping breaks. Restricted BM radiation pilots illustrate additional signed drift from cooling and absorption. These calculations are not independent fluid or radiation-code calibrations.

The known-truth synthetic exercise shows that the conditional procedure can control false certification when valid allowances are supplied and loses power when errors increase. The published VLBI examples do not establish the requisite regime or independent density, energy and morphology restrictions. A positive certificate would constrain net energy evolution rather than the engine mechanism; non-certification does not imply constant energy. External fluid and radiation convergence, calibrated geometry and independent auxiliary bounds are needed for a physical application. The exploratory fluid benchmark, reported in the ancillary material [39], does not establish the normalization budgets. No astronomical energy-growth detection is claimed.
\section*{Acknowledgments}
We thank the developers and maintainers of the scientific software used in this work.
\section*{Data availability}
The data and code supporting this article are available in the accompanying ancillary material [39] and associated research archive.

These include the chromatic synchrotron grids, finite-interval and multi-frequency calculations, cooling and absorption pilots, and numerical refinement and direct-quadrature checks in Sec.~X; the corresponding computational and figure-generation scripts for Figs.~4--9; reconstructed figure-generation code for Figs.~1--3 using the printed equations and Table~III; the selected published VLBI measurements and fitting code for Sec.~XI; a recovered summary of the 12-candidate eligibility screen; and the hydrodynamic pilot records and solver described in the ancillary hydrodynamic supplement.

No new observational data were collected. The published VLBI diameters and expansion slopes in Sec.~XI were transcribed from Refs.~[27,35--38].

The seeded code, example visibility records, and all trial-level intervals in \texttt{anc/synthetic} allow independent regeneration of the synthetic experiment in Sec.~VIII from the specifications stated in the text. This is a new reconstruction with a different random seed, not the original Table~III realizations: it yields 183 of 5,000 noisy-growth certificates rather than 197, while retaining the qualitative conclusions. The original trial records and mathematical-verification records, including the 500 random-graph checks in Sec.~VI~C, are not included. Requests for the original generation scripts for Figs.~1--3 and the full eligibility-screen records should be directed to the corresponding author.
\section*{Author contributions}
Sachin Pandey: Conceptualization, methodology, formal analysis, software, investigation, visualization, writing---original draft. K. K. Sharma: Supervision, methodology, scientific guidance, writing---review and editing.
\section*{Funding}
This research received no specific grant from any funding agency in the public, commercial or not-for-profit sectors.
\section*{Declaration of competing interests}
The authors declare that they have no known competing financial interests or personal relationships that could have influenced the work reported in this paper.

\appendix
\section{Density-coupled normalization error}
In a global power-law medium, let $A=4-k\in[2,4]$ and $w=2h-1$. Eq.~(8) becomes $e=Ar-1+\delta_E+\delta_t$, with $r=w+\delta_t$. Assume $w\in[l,u]$, $|\delta_t|\le\eta_t$, $|\delta_E|\le\eta_E$, a closed physical radius-slope interval $0<r_0\le r\le r_1<1$, and a deceleration margin $r+\delta_t\le1-\zeta$, $\zeta>0$. The latter follows from $d\ln\Gamma_{\rm sh}^2/d\ln t=r+\delta_t-1$; for secants it restricts net evolution only. At fixed $r$ the allowed time-normalization slope is
\begin{align}
d_-(r)&=\max(-\eta_t,r-u),\\
d_+(r)&=\min(\eta_t,r-l,1-\zeta-r).
\end{align}
The condition $d_-(r)\le d_+(r)$ yields
\begin{align}
r_-&=\max(r_0,l-\eta_t),\\
r_+&=\min\left(r_1,u+\eta_t,1-\zeta+\eta_t,\frac{1-\zeta+u}{2}\right).
\end{align}
If $r_->r_+$ the local set is empty. Otherwise both $Ar+d_-(r)$ and $Ar+d_+(r)$ increase strictly in $r$ since their piecewise derivatives lie in $\{A-1,A,A+1\}$. Therefore
\begin{align}
e_-(A)&=Ar_--1-\eta_E+d_-(r_-),\\
e_+(A)&=Ar_+-1+\eta_E+d_+(r_+).
\end{align}
Define $c_-=-1-\eta_E+d_-(r_-)$ and $c_+=-1+\eta_E+d_+(r_+)$. The exact density anchors are $L=\max[\underline A,(q-c_+)/r_+]$ and $U=\min[\overline A,(Q-c_-)/r_-]$. Applying Sec.~VI C gives $\max(q,r_-A^-+c_-)$ and $\min(Q,r_+A^++c_+)$. Correlated normalizations or additional trajectory constraints are not included. No numerical value of $\eta_E,\eta_t$ or $\zeta$ is calibrated here.
\section{Alternative confidence procedures and geometric numerical error}
\subsection{Joint-region and ratio inversion}
For a common density $A\in[2,4]$, a comparison floor $e_j\ge-\lambda$ and a proposed cap $e_i\le\tau>-1$, put $c_0=1-\lambda$, $v=1+\tau$. The cap and floor are feasible at specified $(r_i,r_j)$ exactly when $\max(2,c_0/r_j)\le\min(4,v/r_i)$, equivalent within the positive physical rectangle to $r_i\le v/2$, $r_j\ge c_0/4$ and $c_0r_i\le vr_j$. Let $P_\tau$ denote the closure of this polygon, $y=2\widehat H-1$, and $\Sigma_r=4\Sigma_H$ for known positive-definite Gaussian covariance. With $|g_l|\le b_l$,
\begin{equation}
d_\tau^2=\min_{r\in P_\tau,\,|z_l|\le2b_l}(y-r-z)^T\Sigma_r^{-1}(y-r-z).
\end{equation}
Under the null, the true values witness feasibility and the minimized statistic is bounded by a $\chi_2^2$ variate. Rejecting above its $1-\alpha$ quantile is conservative; the minimized statistic need not itself have this distribution. Inverting nested nulls gives a lower confidence limit. If the unrestricted comparison model is incompatible, flag it rather than declaring growth.

For a common-density ratio $m=r_i/r_j>0$ (see [30] for the classical ratio problem), $e_i\ge c_0m-1$. For each fixed null $m\le m_0$, the statistic
\begin{align}
T(m_0)={}&y_i-m_0y_j-2b_i-2m_0b_j\notag\\
&-z_{1-\alpha}\sqrt{\Sigma_{r,ii}+m_0^2\Sigma_{r,jj}-2m_0\Sigma_{r,ij}}
\end{align}
exceeds zero with probability at most $\alpha$. The lower ratio endpoint is $\inf\{m_0\ge0:T(m_0)\le0\}$, returning zero and a diagnostic if the set is empty. Acceptance at the true $m$ implies the lower endpoint is no larger than $m$, establishing conditional coverage without a Gaussian approximation to the ratio. For the non-losing comparison, the direct contrast alternative uses
\begin{multline*}
L_\Delta=\widehat H_i-\widehat H_j-z_{1-\alpha}\sqrt{\Sigma_{H,ii}+\Sigma_{H,jj}-2\Sigma_{H,ij}}\\-b_i-b_j.
\end{multline*}
If $L_\Delta>0$, $e_i\ge4L_\Delta>0$ at the nominal confidence level. These methods require prespecification or selection adjustment [31]. In the illustrative independent-error example, the joint-region lower endpoints at $b=0,0.01,0.02$ are $0.21045,0.08659,-0.02466$; the ratio endpoints are $0.28787,0.15541,0.03708$. Their different power is not evidence that any physical drift allowance is justified. The corresponding numerical records are described in the original study; they are not independently reproduced here.
\subsection{Sensitivity of the apparent-edge maximum}
Let $M_t=\max_T P(T;t)>0$ on a common compact laboratory-time domain for two trajectories $R$ and $\widehat R$ with physically admissible maximizing epochs. Then $|\widehat M_t-M_t|\le\sup_T|\widehat R^2-R^2|=\epsilon_t M_t$. This follows by bounding each objective by the other plus the uniform error. If $\epsilon_t<1$, both maxima are positive and $|\ln(\widehat R_\perp/R_\perp)|\le-\frac12\ln(1-\epsilon_t)$. Thus
\begin{equation}
|\widehat h-h|\le\frac{-\ln(1-\epsilon_a)-\ln(1-\epsilon_b)}{2\ln(t_b/t_a)}.
\end{equation}
By the envelope principle [12], at an isolated smooth interior maximum the first-order estimate is $\delta R_\perp/R_\perp\simeq\Gamma_{\rm sh}^2\delta R/R$. A small radial shock-location error can therefore be amplified at high Lorentz factor. Grid differences are not certified uniform error relative to the true physical shock trajectory; the above inequality cannot be populated with such differences without further justification.
\section{Physical interpretation of the energy exponent}
\subsection{Refreshed ejecta under an energy-tracking assumption}
Slower ejecta can catch up with a decelerating blast wave and increase its energy [3,32]. Consider the restricted asymptotic model in which the cumulative available kinetic energy above Lorentz factor $\gamma$ scales as $E_{\rm ej}(>\gamma)\propto\gamma^{-a}$, $a\ge0$, and the forward-shock effective energy tracks this cumulative energy evaluated at a Lorentz factor proportional to $\Gamma_{\rm sh}$. Assume negligible energy loss, fixed $k$ and a constant dimensionless similarity normalization. This is an energy-tracking approximation, not a reverse-shock solution. Using $\Gamma_{\rm sh}^2\propto t^{r-1}$ gives $e=a(1-r)/2$. In combination with Eq.~(4),
\begin{align}
e&=\frac{a(3-k)}{2(4-k)+a},\\
r&=\frac{2+a}{2(4-k)+a},\\
h&=\frac12+\frac{2+a}{2[2(4-k)+a]},\\
a&=\frac{2(4-k)e}{3-k-e}=\frac{2[(4-k)r-1]}{1-r}.
\end{align}
The branch is valid for $0\le e<3-k$. At $a=0$ one recovers constant-energy expansion; as $a\to\infty$, the formal limit is $r\to1$ and $h\to1$, at the boundary of deceleration. In this model the exact allowed interval for $a$ at known $r$ follows by mapping the density interval monotonically through the last expression, intersecting with $a\ge0$. For example, at $h=0.72$ and $k\in[0,2]$, the raw range is $[-0.429,2.714]$; the energy-tracking model restricts it to $[0,2.714]$. The negative raw endpoint is not a physical negative ejecta index. Even perfect geometry would not distinguish a refreshed shock from a suitably chosen continuous injection history with identical $E(t)$.
\subsection{Net growth versus central-engine activity}
For an idealized effective deposition law $dE/dt=L_0t^{-q}$ in arrival-time coordinates, the energy-injection-dominated, non-losing limit for $q<1$ yields $e=1-q$ (after neglecting a finite initial energy term). The observer-time deposition law is not necessarily the engine luminosity history: reverse-shock propagation, light-travel delays and losses may modify the relation [1,3]. In a pure power-law phase with these assumptions, $q=2-(4-k)(2h-1)$. More generally, if $dE/dt=L_{\rm dep}-L_{\rm loss}$, the measured effective exponent fixes only $t(L_{\rm dep}-L_{\rm loss})/E$. A positive bound constrains the difference and does not identify magnetar spin-down, fallback accretion or refreshed shocks uniquely. This separation of net evolution from injection mechanism is a central limitation of any size-only inference.

\end{document}